\documentclass[10pt,conference]{IEEEtran}
\usepackage[T1]{fontenc}
\usepackage{amsmath,amssymb}
\usepackage{microtype,graphicx,xcolor,booktabs,tabularx,enumitem,balance,cite}
\definecolor{accent}{HTML}{205785}
\usepackage[colorlinks=true,urlcolor=accent,citecolor=accent,linkcolor=accent]{hyperref}
\hypersetup{
  pdftitle={LoopSlice-CIM: Cross-Loop Incremental Compute-in-Memory for Looped LLMs},
  pdfauthor={Junyi Chen},
  pdfdisplaydoctitle=true
}
\begin{document}

\title{LoopSlice-CIM: Cross-Loop Incremental Compute-in-Memory for Looped LLMs}

\author{\IEEEauthorblockN{Junyi Chen}
\IEEEauthorblockA{IEIT SYSTEMS, Beijing, China}}

\maketitle
\thispagestyle{plain}

\begin{abstract}
Deploying reasoning-capable large language models (LLMs) at the edge demands compact parameter counts. Looped LLMs reduce model size by reusing one shared block across 3--32 passes per token, with deeper loops scaling multi-step reasoning without adding weights. Because each pass applies the same weights to refine one token's hidden state, looped LLMs exhibit high weight reuse and cross-loop correlation suited to digital compute-in-memory (CIM) acceleration. On edge SRAM-CIM chips, however, on-chip storage cannot hold a 0.6B--3.5B shared block; during batch-1 decoding in this weight-streamed regime, intermediate projections evict one another, forcing off-chip DDR4 weight reads and 96 B macro reprogramming on every pass. We propose \textbf{LoopSlice-CIM}, an incremental streamed-CIM architecture that exploits cross-loop state evolution to combine column activation deltas and 4-bit low-bit response reuse on one W8 DDR4 layout and a shared front end. For deep-loop models with converging states, its \emph{joint} (column-and-bit) mode cuts 32-loop Huginn-3.5B request latency by 35.7\% and decode latency by 40.1\% over dense W8 CIM, while outperforming bit-only reuse in both latency and energy. On shallow-loop models (Ouro, ARLoop, Huginn-M) with larger state jumps, the same hardware falls back to bit-exact column slicing with zero quantization error. In Nangate45 at 200 MHz, the shared front end cuts synthesis area by 43.7\% and fits post-route within the original area budget. We further analyze how write-port expansion and 32-row page boundaries constrain streamed-CIM speedup, and show that a 512 KiB history buffer captures most full-history gains.
\end{abstract}

\section{Introduction}
\begin{figure}[t]
\centering
\includegraphics[width=\columnwidth]{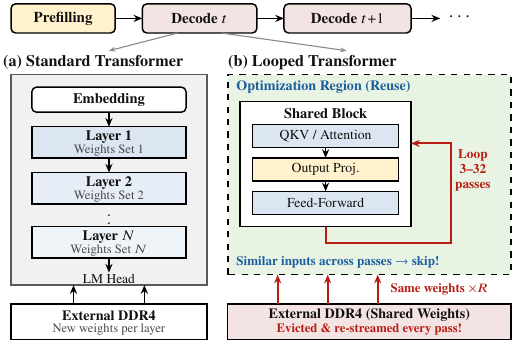}
\caption{Standard vs.\ looped transformer execution on streamed CIM: one shared block repeats across passes with correlated inputs.}
\label{fig:loop_compare}
\end{figure}

Deploying reasoning-capable large language models (LLMs) under edge memory and power budgets demands compact parameter counts. Looped LLMs such as Ouro~\cite{ouro}, ARLoop~\cite{arloop}, and Huginn~\cite{huginn} reduce parameter footprint by applying one shared transformer block 3--32 times per token, with deeper loops scaling multi-step test-time reasoning without adding weights (Fig.~\ref{fig:loop_compare}). Repeatedly applying one weight block to refine a token's hidden state produces high weight reuse and pass-to-pass correlation, which digital compute-in-memory (CIM) can exploit. On area-constrained edge SRAM-CIM chips, however, on-chip storage is far smaller than a 0.6B--3.5B shared block, forcing weight-streamed execution from off-chip DDR4. During batch-1 decoding, intermediate projections evict one another before the next pass, forcing conventional streamed CIM to re-read the same weights and reprogram the macro every pass.

\begin{figure*}[t]
\centering
\includegraphics[width=\textwidth]{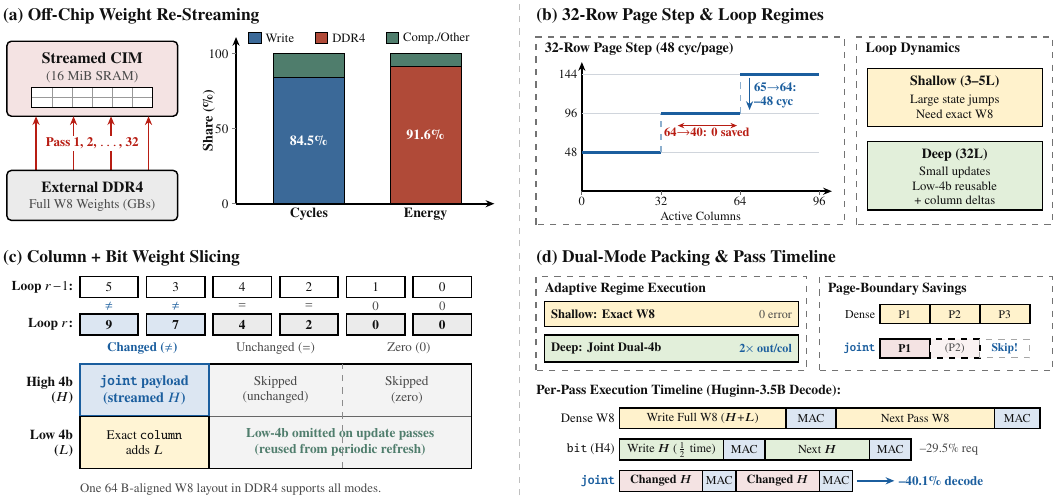}
\caption{Streamed-CIM bottlenecks and LoopSlice-CIM overview. (a) Macro programming (84.5\% of cycles) and DDR4 reads (91.6\% of dynamic energy) dominate streamed execution. (b) 32-row page step behavior across shallow and deep loop regimes. (c) Unified column-and-bit slicing from one DDR4 W8 layout. (d) Dual-mode packing cuts Huginn-3.5B decode latency by 40.1\%.}
\label{fig:overview}
\end{figure*}

This streaming splits latency and energy bottlenecks across interfaces (Fig.~\ref{fig:overview}a): DDR4 weight reads take 91.6\% of projection dynamic energy, while 96 B macro programming takes 84.5\% of projection cycles. Meanwhile, iterative refinement exposes a temporal dimension shaped by loop depth and state convergence (Fig.~\ref{fig:overview}b). Deep-loop models such as 32-pass Huginn-3.5B show converging states across passes, enabling low-bit response reuse and cross-loop column deltas to work together. Shallow-loop models (3--5 passes) have larger state jumps and require bit-exact W8 execution.

We design LoopSlice-CIM around this cross-loop state evolution, combining column-level activation deltas with 4-bit low-bit response reuse under one pre-scale integer recurrence $A(P,r)=A(P,b)+P(q_r-q_b)$ (Section~\ref{sec:method}). This recurrence supports two execution modes: an \emph{exact} mode applying bit-exact W8 column slicing for shallow loops, and a \emph{joint} mode pairing high-4-bit column deltas with low-4-bit response reuse for deep loops. Both modes read from one 64 B-aligned W8 weight layout in DDR4 and feed a reconfigurable dual-4-bit/W8 CIM macro through common scanner, packer, and recovery logic. Place-and-route in Nangate45 at 200 MHz closes timing with zero DRC violations, passes 1,152 gate-level test vectors, and keeps total chip area within the original 87.32 mm$^2$ budget.

We evaluate LoopSlice-CIM in native CIMFlow platform across seven open looped checkpoints from Ouro, ARLoop, and Huginn, along with a 16-book exact study covering 27.16M bit-exact output vectors (Sections~\ref{sec:results} and~\ref{sec:ppa}). \emph{Exact} column slicing accelerates shallow models by up to 15.3\% without quantization error, while \emph{joint} mode cuts Huginn-3.5B request latency by 35.7\% and decode latency by 40.1\%. We also verify cross-loop correlation with a shifted-token check and examine how hardware bottlenecks and bounded on-chip history govern streamed-CIM gains.

\section{Cross-Loop Incremental Execution}
\label{sec:method}

\subsection{Pre-Scale Integer Recurrence}
Each signed 8-bit weight matrix $W$ is split into signed high 4-bit weights $H\in[-8,7]$ and unsigned low 4-bit weights $L\in[0,15]$ such that $W = 16H + L$, with odd-centered low-bit matrix $D = 2L - 15 \in [-15, 15]$. For a quantized activation vector $q_r$ at pass $r$, a retained weight component $P\in\{W, H\}$, and a reference pass $b\in\{\emptyset, r-1\}$ (with $A(P,\emptyset)=0$ and $q_{\emptyset}=0$), all LoopSlice-CIM modes obey:
\begin{equation}
A(P, r) = A(P, b) + P(q_r - q_b).
\end{equation}
Evaluating the recurrence before multiplying by pass-specific activation scales avoids scale-mismatch error when $s_r \neq s_{r-1}$. If an integer difference $q_r - q_{r-1} \in [-254, 254]$ exceeds the signed 8-bit input range, the front end splits it into exact signed sub-passes. Varying $(P, b)$ yields four operating modes (Fig.~\ref{fig:overview}c).

For bit-exact execution ($P=W$), setting $b=\emptyset$ performs zero-skipping (\emph{skip}), and setting $b=r-1$ adds cross-loop column deltas (\emph{column}), producing INT32 outputs identical to dense W8A8. For deep-loop models that pass a pre-deployment convergence check ($P=H$), periodic \emph{refresh} passes run full $W$ and store the low-bit integer response $R_a = Dq_a$ in a parity-shared compressed format. Subsequent \emph{update} passes stream only $H$ and reconstruct $2\hat{y}_r = 32 A(H,r) + 15\sum q_r + R_a$. Keeping $b=\emptyset$ gives bit-only (\emph{bit}) or bit+zero-skip (\emph{joint\_zero}) execution. Setting $b=r-1$ gives \emph{joint} mode, which evaluates $A(H,r) = A(H,r-1) + H(q_r - q_{r-1})$ on update passes and skips both low-4-bit planes and zero or unchanged high-4-bit columns. Because $R_a$ is refreshed every period while $A(H,r-1)$ tracks the immediately preceding pass, the two states are managed independently in on-chip SRAM.

\begin{figure*}[t]
\centering
\includegraphics[width=\textwidth]{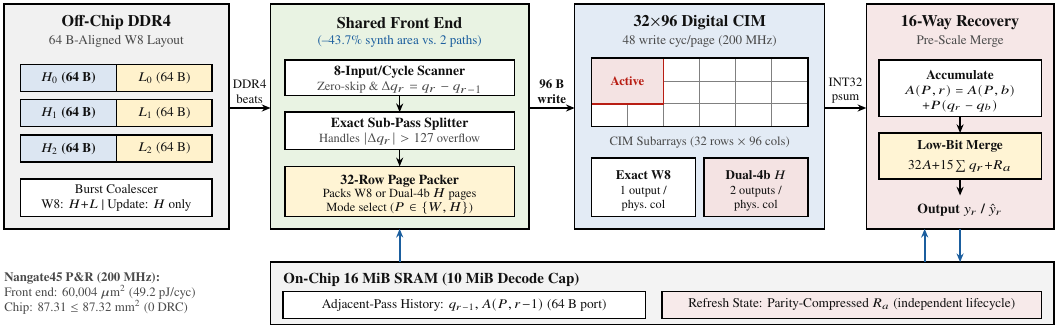}
\caption{LoopSlice-CIM hardware organization. One 64 B-aligned W8 DDR4 layout feeds a shared scanner, packer, and 16-way recovery stage, streaming full W8 or dual-4-bit $H$ rows into the 32$\times$96 macro while managing $R_a$ and $A(P,r{-}1)$ independently.}
\label{fig:arch}
\end{figure*}

\subsection{Memory Layout and Hardware Organization}
Fig.~\ref{fig:arch} shows the hardware organization. LoopSlice-CIM stores one W8 weight layout in off-chip DDR4, partitioning each input coordinate's $H$ and $L$ payloads into independently readable 64 B-aligned blocks. Full-W8 passes read both blocks and reconstruct 8-bit weights; update passes read only $H$ blocks and pack two logical outputs' signed 4-bit weights into each physical column of the 32$\times$96 CIM macro, doubling output throughput per macro page. Off-chip transfers coalesce only across physically contiguous requests, charging burst breaks when skipped $L$ blocks or skipped coordinates fragment access. Sharing one scanner, page packer, and 16-way recovery stage reduces front-end synthesis area by 43.67\% versus separate exact and bit-slice front ends.

\section{Experimental Design}
We integrate LoopSlice-CIM into the native simulator CIMFlow~\cite{cimflow}, matching the unmodified dense baseline. All models use a common hardware configuration (Table~\ref{tab:setup}): a 200 MHz W8A8/dual-4-bit CIM core (32 rows $\times$ 96 physical columns, 96 B write port, 16 MiB on-chip SRAM with a 10 MiB decode buffer cap, dual-channel DDR4). We evaluate two suites: (1) a seven-checkpoint evaluation suite covering Ouro (1.4B, 1.4B-Thinking, 2.6B; 4 passes), ARLoop (1.2B, 0.6B; 3 passes), Huginn-M (5 passes), and Huginn-3.5B (32 passes; refresh at passes 5, 13, 21 with 7 update passes per period; passes 1--4 and 29--32 full W8) with post-route incremental circuit energy included in every run; and (2) a 16-book exact study (PG-19~\cite{pg19}, across the five Ouro/ARLoop checkpoints) measuring format trade-offs, bounded history, and cross-document variance.

\begin{table}[t]
\centering
\caption{Evaluation settings. Recurrent projections execute in CIMFlow.}
\label{tab:setup}
\footnotesize
\renewcommand{\arraystretch}{1.12}
\setlength{\tabcolsep}{4pt}
\begin{tabularx}{\columnwidth}{@{}l>{\raggedright\arraybackslash}X@{}}\toprule
\textbf{Component} & \textbf{Setting}\\\midrule
Main suite & 7 checkpoints: Ouro (1.4B, 1.4B-T, 2.6B; 4L), ARLoop (1.2B, 0.6B; 3L), Huginn-M (5L), Huginn-3.5B (32L)\\
16-book suite & 5 Ouro/ARLoop checkpoints $\times$ 16 PG-19 books~\cite{pg19} (80 requests/config)\\
Workload & Batch 1, 512 prefill + 128 decode tokens with KV cache\\
CIM hardware & 200 MHz, 32$\times$96 macro (W8 or dual-4b $H$), 96 B write port, 16 MiB SRAM (10 MiB decode cap), dual-ch DDR4\\
System \& PPA & Attention, KV traffic, non-recurrent layers, head, quantization, 1.19 W background power, post-route Nangate45 RTL energy\\
\bottomrule\end{tabularx}
\end{table}

\section{Evaluation and Deep-Loop Ablation}
\label{sec:results}

\subsection{Seven-Checkpoint Performance}
\begin{figure*}[t]
\centering
\includegraphics[width=\textwidth]{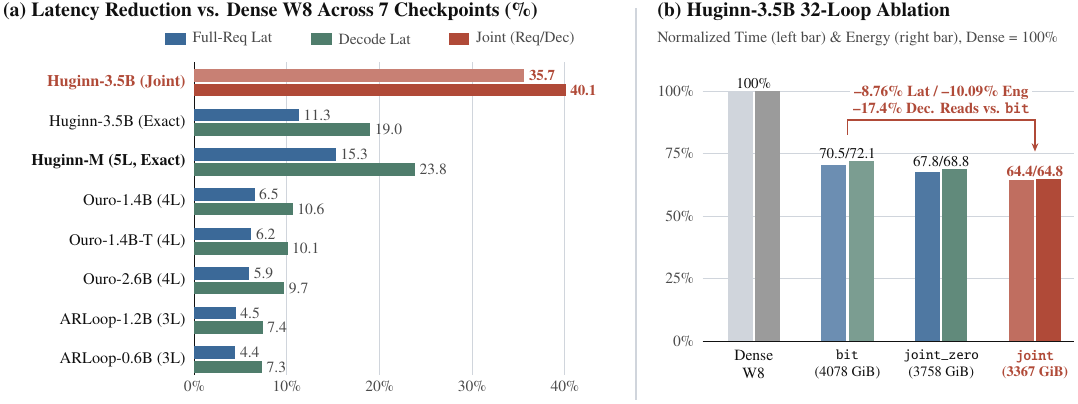}
\caption{Seven-checkpoint speedups and Huginn-3.5B ablation. (a) Request and decode latency reductions vs.\ dense W8 CIM. (b) Composing \emph{joint\_zero} and \emph{joint} over \emph{bit} cuts decode traffic by 17.4\%, adding 8.76\% latency and 10.09\% energy savings.}
\label{fig:results}
\end{figure*}

Table~\ref{tab:results} and Fig.~\ref{fig:results}a summarize latency and energy reductions relative to dense W8 CIM on the same platform, including post-route circuit energy. Across the five shallow-loop Ouro and ARLoop models, exact column slicing reduces request latency by 4.44--6.50\% and decode latency by 7.32--10.62\%, while adding less than 0.6\% energy overhead compared with a dedicated exact-only front end. Because 5-loop Huginn-M has stronger cross-loop similarity, exact execution cuts its request latency by 15.31\% and decode latency by 23.83\%: zero skipping removes 21.49\% of decode reads, and cross-loop deltas remove 21.20\% of the remaining reads (38.14\% combined), adding 7.38\% request speedup beyond zero skipping.

\begin{table*}[t]
\centering
\caption{Seven-checkpoint reductions relative to same-platform dense W8 CIM (\%).}
\label{tab:results}
\footnotesize
\renewcommand{\arraystretch}{1.12}
\setlength{\tabcolsep}{6pt}
\begin{tabular*}{\textwidth}{@{\extracolsep{\fill}}lclrrrr@{}}\toprule
 & & & \multicolumn{4}{c}{\textbf{Reduction vs.\ Dense W8 (\%)}} \\\cmidrule(l){4-7}
\textbf{Checkpoint} & \textbf{Loops} & \textbf{Mode} & \textbf{Req.\ Lat.} & \textbf{Req.\ Eng.} & \textbf{Dec.\ Lat.} & \textbf{Dec.\ Eng.}\\\midrule
Ouro-1.4B & 4 & Exact (\emph{column}) & 6.50 & 6.86 & 10.62 & 10.23\\
Ouro-1.4B-Thinking & 4 & Exact (\emph{column}) & 6.17 & 6.48 & 10.07 & 9.70\\
Ouro-2.6B & 4 & Exact (\emph{column}) & 5.92 & 6.21 & 9.71 & 9.36\\
ARLoop-1.2B & 3 & Exact (\emph{column}) & 4.48 & 4.65 & 7.39 & 7.24\\
ARLoop-0.6B & 3 & Exact (\emph{column}) & 4.44 & 4.70 & 7.32 & 7.26\\
Huginn-M & 5 & Exact (\emph{column}) & 15.31 & 16.52 & 23.83 & 22.53\\
Huginn-3.5B & 32 & Exact (\emph{column}) & 11.32 & 12.34 & 19.00 & 18.47\\
Huginn-3.5B & 32 & Joint (\emph{joint}) & 35.65 & 35.17 & 40.11 & 39.01\\
\bottomrule\end{tabular*}
\end{table*}

\subsection{Deep-Loop Ablation on Huginn-3.5B}
On 32-loop Huginn-3.5B, the single-core dense W8 baseline takes 1,109.31 s and consumes 2,151.69 J. Exact column slicing lowers this to 983.77 s and 1,886.22 J (down 11.32\% and 12.34\%), while bit-only reuse (\emph{bit}) reaches 782.39 s and 1,551.43 J (down 29.47\% and 27.90\%). Under the same low-bit numerical reference (Fig.~\ref{fig:results}b), adding zero skipping (\emph{joint\_zero}) brings request cost down to 751.85 s and 1,481.35 J, saving 3.90\% latency and 4.52\% energy over \emph{bit}. Enabling cross-loop $H$ deltas (\emph{joint}) reaches 713.86 s and 1,394.85 J, cutting full-request latency by 35.65\% and energy by 35.17\% over dense W8 (40.11\% and 39.01\% in decode). Compared with \emph{bit}, \emph{joint} cuts decode weight reads from 4,077.86 GiB to 3,367.04 GiB (-17.43\%, or -44.52\% vs.\ dense W8). That saves 68.53 s (-8.76\% request latency, -14.76\% decode) and 156.58 J (-10.09\% request energy, -14.60\% decode) at a cost of 1.08 MiB extra history, keeping total history at 2.04 MiB and total decode SRAM at 8.99 MiB (within the 10 MiB cap).

\subsection{Quality and Admission}
A pre-deployment convergence check ($2\langle R_a, R_r\rangle > \|R_a\|^2$ across projection types and loop offsets) separates deep and shallow models. Huginn-3.5B passes with a mean squared-error ratio of 0.117 (max 0.178). Across 16 documents, it incurs a +0.195\% mean relative perplexity shift and 0.00761 KL divergence (-44.68\% KL vs.\ dropping low-bit responses, with 94.78\% top-1 token match), and parity-shared compression halves 92.89\% of 32-output groups. Four-loop Ouro gives ratios of 0.820--0.847 (max 1.033) and is rejected, since forced reuse increases perplexity by 206.19\%; it therefore runs in \emph{exact} W8 mode.

\section{Analysis, Bottlenecks, and PPA}
\label{sec:ppa}

\subsection{Shifted-Token Sanity Check}
\begin{figure*}[t]
\centering
\includegraphics[width=\textwidth]{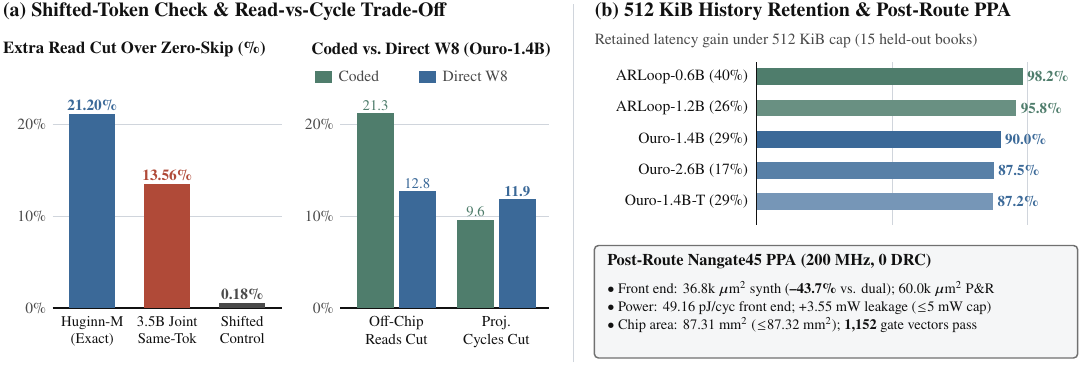}
\caption{Verification, trade-offs, bounded history, and PPA. (a) Shifted-token check (13.56\%$\to$0.18\% on Huginn-3.5B) and coded vs.\ direct W8 trade-off on Ouro-1.4B. (b) 512 KiB history cap (retaining 87.2--98.2\% speedup) and post-route Nangate45 PPA summary.}
\label{fig:ppa}
\end{figure*}

To verify that read savings come from same-token cross-loop correlation rather than generic activation sparsity, we run a shifted-token check on Huginn-3.5B (Fig.~\ref{fig:ppa}a, left). Out of 55,296 eligible projections, \emph{joint} takes the cross-loop delta path 52,740 times and cuts decode weight reads by 13.56\% beyond zero skipping. Shifting the cached prior state by one token drops that extra read reduction from 13.56\% to 0.18\%.

\subsection{Bottlenecks and Bounded History}
Across the 16-book exact study on the five Ouro and ARLoop checkpoints (27.16M bit-exact output vectors), direct W8 cuts decode projection cycles by 8.12--11.86\%, request latency by 4.42--6.65\% (mean 5.62\%), and request energy by 5.19--7.55\%. Three hardware effects explain these results.

Lossless column coding saves off-chip bytes but fewer macro cycles (Fig.~\ref{fig:ppa}a, right). Across the five models, coding cuts off-chip reads by 17.08--21.26\% versus 9.04--12.77\% for direct W8, yet reduces cycles less on every checkpoint (5.33--9.64\% vs.\ 8.12--11.86\%) because decoded weights still expand to full width on the 96 B macro write port. Under background power $P$, direct W8 uses less total energy whenever $P > P^* = \Delta E_{\mathrm{dyn}}/\Delta T$, which lies between 0.301 W and 0.954 W across the five models and stays below the 1.191 W baseline.

Packing rows into 32-row pages (48 write cycles/page) creates a step-function boundary (Fig.~\ref{fig:overview}b). Removing columns without crossing a 32-row boundary saves zero write cycles, which limits ARLoop's 51.7--52.3\% cross-loop update rate to 0.20\% extra latency reduction over zero skipping, compared with 1.26--1.49\% on Ouro and 7.38\% on Huginn-M. Third, capping history at 512 KiB (calibrated on one book and tested on 15 held-out books, improving all 75 requests) tracks 16.7--40.3\% of projections while retaining 87.2--98.2\% of full-history speedup (Fig.~\ref{fig:ppa}b).

\subsection{Post-Route PPA and Verification}
We synthesize, place, and route the shared front end (8-input/cycle scanner, 16-way recovery, and 64 B history port) together with column logic in Nangate45 at 200 MHz. All runs close timing at the 5 ns period with zero DRC or routing violations and non-negative setup/hold slacks. Front-end synthesis area drops from 65,327 $\mu\text{m}^2$ for two separate front ends to 36,796 $\mu\text{m}^2$ (-43.67\%). Post-route areas are 60,004 $\mu\text{m}^2$ for the shared front end (2.492 ns setup slack, 1.33 mW leakage), 3,174 $\mu\text{m}^2$ per W8 column, and 4,072 $\mu\text{m}^2$ per dual-4-bit column. Even with a 1.2$\times$ placement factor and without subtracting replaced baseline control logic, total chip area is 87.3148 mm$^2$, fitting within the 87.3213 mm$^2$ budget while keeping all 96 physical columns.

Post-route gate-level simulation passes all 1,152 test vectors. Measured active energy is 49.16 pJ/cycle for the shared front end, plus 0.986 pJ per W8 column and 1.077 pJ per dual-4-bit column, with 3.55 mW incremental leakage (budgeted at 5 mW). Even if incremental dynamic circuit energy is doubled, Huginn-3.5B \emph{joint} retains 34.84\% request energy savings (10.06\% over \emph{bit}) and Ouro retains 5.68--6.34\%. Across the seven-checkpoint suite, all 65,536 Huginn-3.5B decode projections match the low-bit integer reference and all 2,193,408 SystemC output vectors match with zero mismatches.

\balance
\section{Related Work and Conclusion}
Prior accelerators target activation sparsity (EIE~\cite{eie}), temporal RNN activation deltas (EdgeDRNN~\cite{edgedrnn}), approximate delta-guided channel selection in looped LLMs (LoopDAS~\cite{loopdas}), and cross-step denoising similarity on CIM (Denim~\cite{denim}). LoopSlice-CIM targets edge weight-streamed digital CIM by unifying bit-level low-bit response reuse and column-level cross-loop deltas on one shared engine and W8 weight layout. Its largest gains arise on deep looped models whose states converge across passes, cutting 32-loop Huginn-3.5B request latency by 35.65\% and decode latency by 40.11\%. On shallow looped models, where fewer passes and larger state jumps preclude low-bit reuse, the same hardware falls back to bit-exact column slicing, yielding 4.44--15.31\% request speedup (up to 23.83\% in decode) with zero quantization error while fitting within the original silicon area budget.

\end{document}